\documentclass[a4paper,fleqn]{cas-dc}

\usepackage[authoryear]{natbib}

\usepackage{amssymb}
\usepackage{amsmath}
\usepackage{xcolor} 
\usepackage{caption}
\usepackage{subcaption}
\hypersetup{breaklinks=true}
\usepackage{colortbl}
\usepackage{placeins}           
\usepackage{cancel}

\newcommand{\stick}{\text{\textquotesingle}}

\newcommand{\nuc}[2]{\mbox{$\mathrm{^{#1}#2}$}}         
\newcommand{\fig}[1]{\mbox{Figure #1}}                  
\newcommand{\tab}[1]{\mbox{Table #1}}                   
\newcommand{\equ}[1]{\mbox{Equation #1}}                
\newcommand{\pirRh}{\mbox{$\mathrm{^{103}Rh(p,n)^{103}Pd}$}}
\newcommand{\pirMo}{\mbox{$\mathrm{^{nat}Mo(p,x)^{95m}Tc}$}}

\def\tsc#1{\csdef{#1}{\textsc{\lowercase{#1}}\xspace}}
\tsc{WGM}
\tsc{QE}

\begin{document}
\let\WriteBookmarks\relax
\def\floatpagepagefraction{1}
\def\textpagefraction{.001}

\shorttitle{Cross-Section Measurement of the \mbox{$\mathrm{^{103}Rh(p,n)^{103}Pd}$} Reaction}    

\shortauthors{S. Juillerat et~al.}

\title [mode = title]{Cross-Section Measurement of the \mbox{$\mathrm{^{103}Rh(p,n)^{103}Pd}$} Reaction\\using Rhodium Targets and an 18~MeV Medical Cyclotron}  



%

\author[bern]{Samuel Juillerat}[type=editor,orcid=0009-0009-5522-9578]
\cormark[1]
\cortext[1]{Corresponding author}
\ead{samuel.juillerat@unibe.ch}
\credit{Conceptualization, Methodology, Investigation, Data curation, Formal analysis, Visualization, Writing – original draft}

\author[bern,teracare]{Gaia Dellepiane}[orcid=0000-0002-2103-7641]
\credit{Methodology, Investigation, Writing – review and editing}

\author[bern]{Lars Eggimann}[orcid=0009-0006-3460-2095]
\credit{Methodology, Investigation, Formal analysis, Writing – review and editing}

\author[wisconsin1,wisconsin2]{Jonathan W. Engle}[orcid=0000-0002-3399-7228]
\credit{Methodology, Investigation, Writing - review and editing}

\author[bern]{Alexander Gottstein}[orcid=0000-0002-9655-2728]
\credit{Methodology, Investigation, Writing – review and editing}

\author[bern]{Eva Kasanda}[orcid=0000-0001-6479-6827]
\credit{Conceptualization, Methodology, Investigation, Formal analysis, Data curation, Validation, Supervision, Writing – review and editing}

\author[bern]{Isidre Mateu}[orcid=0000-0001-8374-0351]
\credit{Conceptualization, Methodology, Investigation, Formal analysis, Data curation, Validation, Supervision, Writing – review and editing}

\author[psi1,psi2]{Nicholas P. {van der Meulen}}[orcid=0000-0001-6077-5594]
\credit{Methodology, Investigation, Writing - review and editing}

\author[bern]{Saverio Braccini}[orcid=0000-0002-6212-897X]
\credit{Conceptualization, Methodology, Resources, Supervision, Project administration, Funding acquisition, Writing – review and editing}

\affiliation[bern]{organization={Albert Einstein Center for Fundamental Physics (AEC), Laboratory for High Energy Physics (LHEP), University of Bern},
            addressline={Sidlerstrasse 5},
            postcode={3012},
            postcodesep = {},
            city={Bern},
            country={Switzerland}}

\affiliation[wisconsin1]{organization={Department of Medical Physics, University of Wisconsin – Madison (UWM)},
            addressline={1111 Highland Ave},
            city={Madison},
            state={WI},
            statesep={},
            postcode={53705},
            country={United States}}

\affiliation[wisconsin2]{organization={Department of Radiology, University of Wisconsin – Madison (UWM)},
            addressline={600 Highland Ave},
            city={Madison},
            state={WI},
            statesep={},
            postcode={53705},
            country={United States}}

\affiliation[teracare]{organization={Tera-Care Foundation},
            addressline={Chemin du Coq-d'Inde 8a},
            postcode={1223},
            postcodesep = {},
            city={Cologny},
            country={Switzerland}}

\affiliation[psi1]{organization={PSI Center for Life Sciences},
            addressline={Forschungsstrasse 111},
            postcode={5232},
            postcodesep={},
            city={Villigen-PSI},
            country={Switzerland}}

\affiliation[psi2]{organization={PSI Center for Nuclear Engineering and Sciences},
            addressline={Forschungsstrasse 111},
            postcode={5232},
            postcodesep={},
            city={Villigen-PSI},
            country={Switzerland}}


\begin{abstract}
Palladium-103 (\nuc{103}{Pd}) and its metastable decay product, rhodium-103m (\nuc{103m}{Rh}), are desirable candidates for Targeted Radionuclide Therapy~(TRT).
The former undergoes Electron Capture (EC) with a half-life of 17 days, while the latter decays via Internal Transition (IT) with a half-life of 56 minutes.
Conversion Electrons (CEs) and Auger Electrons (AEs) are emitted in both decays.
Due to their short range in tissue, they are well suited for TRT.
Several methods exist for producing \nuc{103}{Pd}, and this study focuses on the proton-induced reaction \pirRh, which is well suited to hospital-based medical cyclotrons.
Cross-section measurements were performed at the Bern Medical Cyclotron (BMC), which delivers an \mbox{18 MeV} proton beam.
The stacked foil technique was applied to irradiate multiple rhodium foils simultaneously.
X-ray spectroscopy was then used to measure the decay of \nuc{103m}{Rh}, which emits \mbox{$\gamma$-rays} at \mbox{39.75 keV}.
The calculated cross sections are in good agreement with the existing experimental nuclear data and theoretical models.
The energy region near the threshold was explored in great detail.
These results were made possible by novel analysis methods that accurately account for the effects of radioactive decay resulting from multiple irradiations that occurred over a period of eight days.
\end{abstract}





\maketitle

\section{Introduction}
\label{sec:introduction}
\begin{figure}[pos=h]
    \centering
    \includegraphics[width=\linewidth]{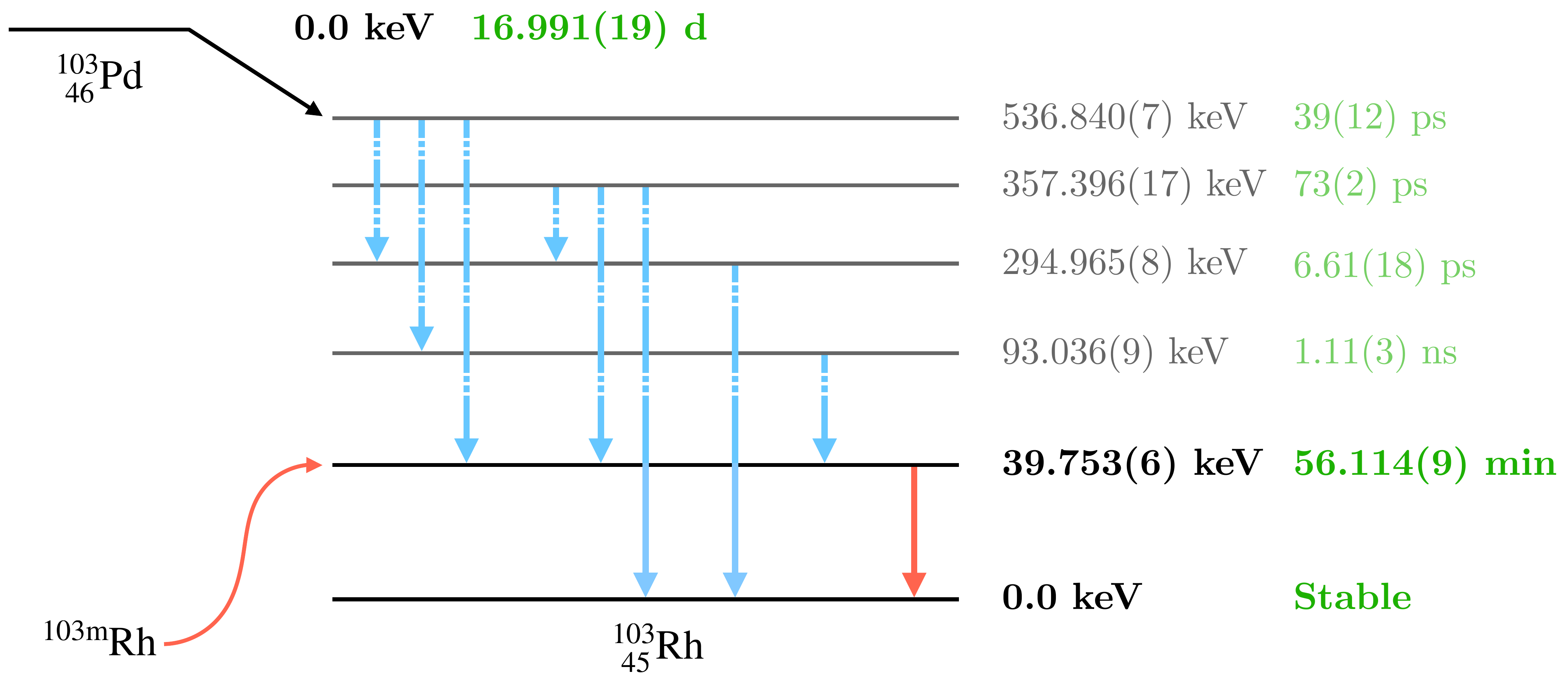}
    \caption{Simplified decay scheme of \nuc{103}{Pd}. The metastable state (\nuc{103m}{Rh}) and its decay to the ground state are highlighted in red. The data were obtained by the `Nuclear Data Sheet for \mbox{$A$ = 103}'~(\cite{NuclearDataSheet_A103}).}
    \label{fig:decay-scheme_Pd-103}
\end{figure}

Radionuclides that emit both Conversion Electrons (CEs) and Auger Electrons (AEs) are promising candidates for Targeted Radionuclide Therapy (TRT) (\cite{paper_lebris, paper_pineau}).
AEs are produced by radionuclides that decay through Electron Capture (EC) or undergo an Internal Transition (IT).
These electrons have very low energies, most typically below 25 keV.
As a result, they deposit their energy over distances ranging from a few nanometres to a few micrometres within tissue.
This leads to a high Linear Energy Transfer (LET), which is effective in causing lethal damage to cancer cells~(\cite{journal_Auger-electrons_therapy}).
In addition, CEs are emitted, with ranges of up to several hundred micrometers in tissue~(\cite{paper_Geeva_Pd-103-electrons}).
Furthermore, radionuclides with a low photon-to-electron ratio are ideal because they limit the dose administered to healthy tissue.
A potential candidate that meets these criteria is palladium-103 (\nuc{103}{Pd}, \mbox{$T_{1/2}\approx17$ d}, \mbox{$7.4$ AEs/decay}~(\cite{paper_Pd-103_Jon})).
It decays via EC to metastable rhodium-103m (\nuc{103m}{Rh}, \mbox{$T_{1/2}\approx56$ min}, \mbox{$5.8$ AEs/decay}~(\cite{paper_Pd-103_Jon})).
In turn, \nuc{103m}{Rh} undergoes IT to its ground state and emits \mbox{$\gamma$-rays} with an energy of 39.75~keV~(\cite{NuclearDataSheet_A103}).
An overview of the decay scheme of \nuc{103}{Pd} is provided in \fig{\ref{fig:decay-scheme_Pd-103}}.
A popular method to produce \nuc{103}{Pd} is by using proton beams and rhodium targets~(\cite{paper_Pd-103_Jon, paper_Bolcaen}).
This can be achieved using a cyclotron such as the Bern Medical Cyclotron (BMC) at the Bern University Hospital (Inselspital).
The general procedure for measuring radionuclide production cross sections at the BMC laboratory is a well-established process.
Several cross-section measurements and production tests of various radionuclides have already been performed, including those of lanthanum, scandium and technetium radioisotopes, which are promising candidates for theranostic applications~(\cite{paper_dellepiane_lanthanum, paper_target-station,paper_dellepiane_technetium}).\\
Accurate knowledge of the production cross section is essential for reliably producing \nuc{103}{Pd}.
The available experimental data for the proton-induced reaction \pirRh\, show two different trends in the low-energy region approaching the threshold.
This study focuses on measuring this cross section from a proton energy of \mbox{18 MeV} down to the threshold, providing valuable data at low energy.
To achieve this, a stack of high-purity rhodium foils was irradiated using the BMC over a period of eight days to allow fluorine-18 (\nuc{18}{F}) production, since the BMC is used for both research and production purposes.
The stack also included aluminium, niobium, and molybdenum foils. A molybdenum foil was used to verify the integrated beam current delivered to the foil stack via the monitor reaction \pirMo~(\cite{monitor-reactions_new}).
Following irradiation, X-ray spectroscopy was performed on the rhodium foils, analysing the \mbox{$\gamma$-ray} peak of \nuc{103m}{Rh} with a photon energy of \mbox{39.75 keV}.
To eliminate the possibility of interference from other decays, the side reactions and reactions of impurities were checked in advance.
As self-attenuation in the rhodium foils is significant at this photon energy, all foils were measured from both sides to account for it precisely.

\FloatBarrier
\section{Materials and Methods}
\label{sec:material-and-methods}
\begin{figure}[pos=h]
    \centering
    \includegraphics[width=0.5\linewidth]{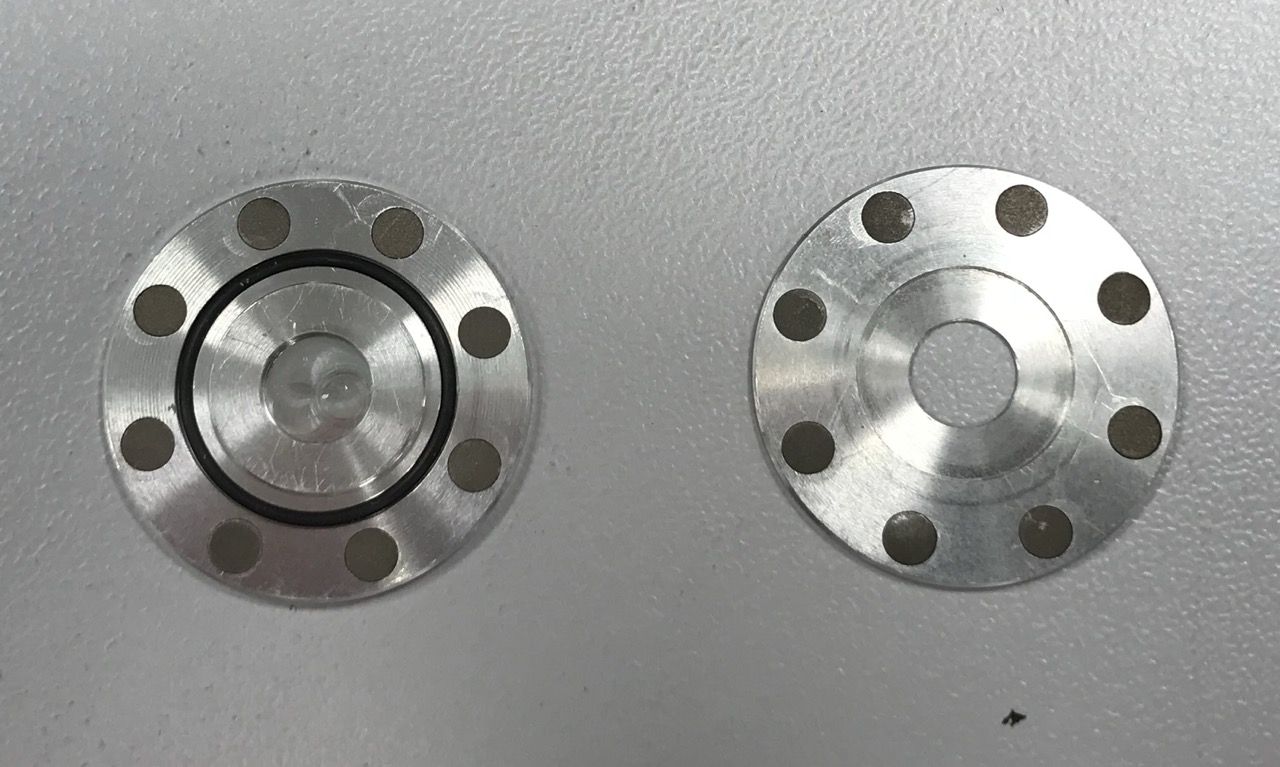}
    \caption{Image of the back (left) and the front (right) of the used coin, which can hold a stack of foils up to a total thickness of \mbox{1 mm} with a diameter of \mbox{6 mm}. The hole at the front is also \mbox{6 mm} in diameter, and a thin aluminium foil is usually used to hold the stack in place.}
    \label{fig:image_coin}
\end{figure}

The BMC laboratory, located at the Bern University Hospital (Inselspital), hosts an IBA Cyclone 18/18 high-current cyclotron.
It can produce a beam of \mbox{18 MeV} protons with currents ranging from a few pA to \mbox{150 \textmu A}~(\cite{paper_cyclotron_Auger, paper_Cyclotron_Braccini}).
The BMC is used for research activities during the day and for producing \nuc{18}{F} at night by \cite{website_SWAN}.
The cyclotron's beam can be extracted through eight exit ports, one of which leads to a separate bunker dedicated to research activities via a 6.5-metre long Beam Transfer Line (BTL), which was used to take the measurements presented in this work.
The BTL comprises steering and focusing magnets that control the position and shape of the beam. It also features a Universal BEam Monitor (UniBEaM), a non-destructive beam profiler developed by the Laboratory for High Energy Physics (LHEP) and licensed and commercialised by the Canadian company D-Pace Inc.~(\cite{paper_cyclotron_Anders, paper_UniBEaM_1}).
A custom target station can be mounted at the downstream end of the BTL and the beam current on target can be measured using an electrometer (Keysight B2985A).
The target station includes a collimator, a target holder, and an electron backscattering suppression ring, and is regularly used for cross-section measurements~(\cite{paper_target-station}).
The target itself consists of a custom component, referred to as the `coin' (see \fig{\ref{fig:image_coin}}), which is used to hold the foil stack in place using magnets.
A modified version of the coin was used, featuring a hole at the front to prevent proton beam degradation.
A thin aluminium foil is typically used to hold the stack in place.
Following irradiation, the rhodium targets' activities were measured using an ultra-high-performance Silicon Drift Detector (X-123 FAST SDD) manufactured by \cite{website_Amptek_FAST-SDD}.
The spectra were acquired using Amptek's associated DPPMCA software~(\cite{website_Amptek_DPPMCA}).
The molybdenum foil used for current verification was measured with an N-type High-Purity Germanium (HPGe) detector (Canberra2019~(\cite{noauthor_mirion_2025})), which is coupled to a preamplifier and to a Lynx digital signal analyser.
Its spectrum was acquired using Genie2k~(\cite{website_Genie}).
The software InterSpec, maintained by \cite{website_InterSpec}, was used to perform spectral analysis of all targets.
The efficiency of the SDD was calibrated using reference sources of \nuc{133}{Ba} and \nuc{241}{Am}.
The resulting efficiency curve was obtained by fitting the experimental data with a model that accounts for the intrinsic detection efficiency, the attenuation in the silicon drift diode of the SDD, and the absorption in the berylium entrance window.
Important effects such as geometry and air attenuation were also taken into account.
The targets were measured at distances of \mbox{7 mm} and \mbox{17 mm} from the SDD.
The HPGe detector's efficiency was calibrated using a multi-peak $\gamma$ source, with the peaks being fitted using the parametric least squares method.
The molybdenum foil was measured at a distance of \mbox{10 cm} from the detector.

\subsection{Foil Stack}
\label{subsec:Foil-stack}
\begin{figure}[pos=h]
    \centering
    \includegraphics[width=1\linewidth]{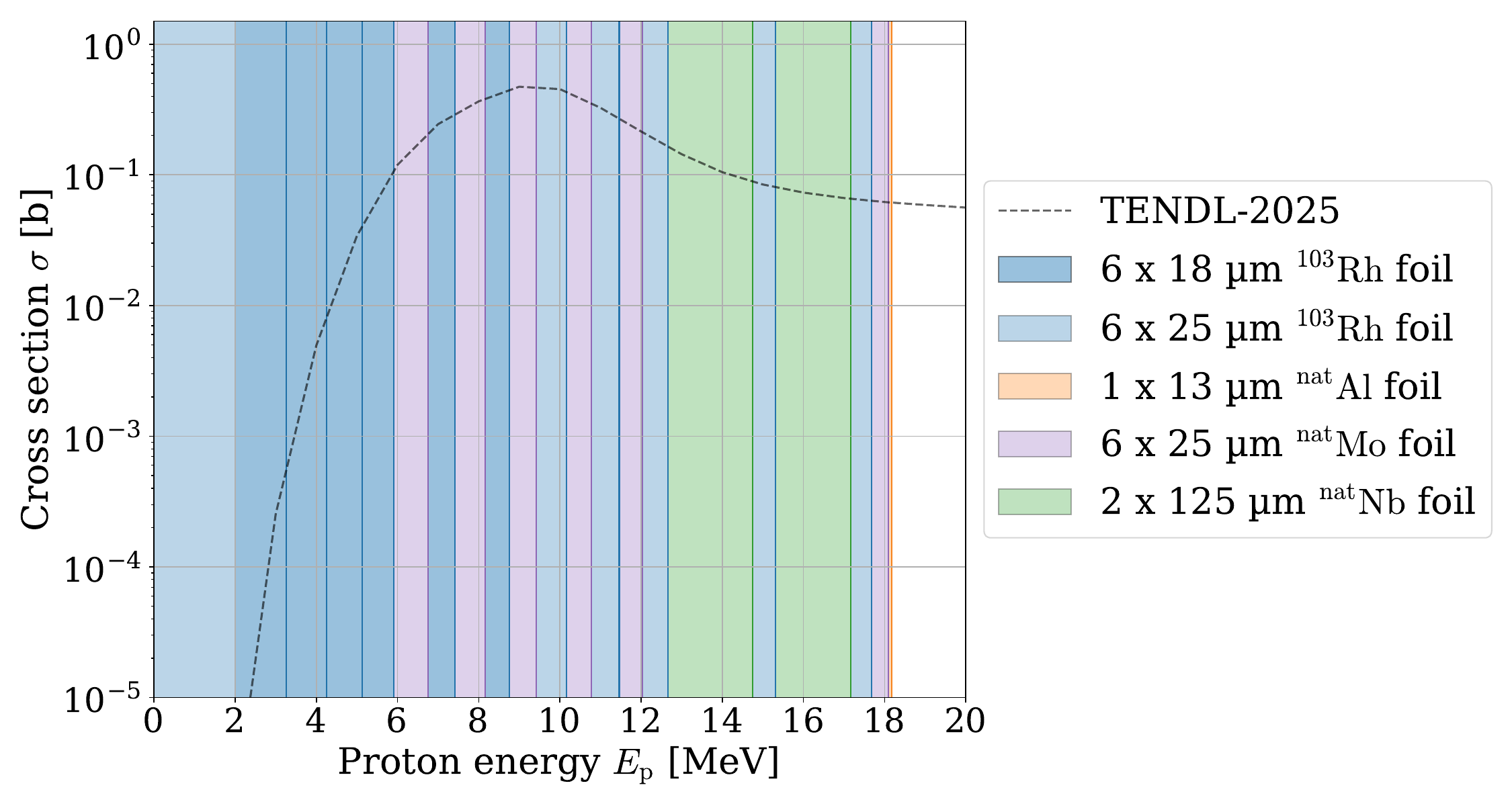}
    \caption{Plot of the final foil stack with an initial beam energy of \mbox{18.12 MeV} and the TENDL-2025 reference line for \pirRh. The molybdenum foil at \mbox{$\sim18$ MeV} was used for integrated beam current verification.}
    \label{fig:plot_cross-section_foils}
\end{figure}

Two different sets of rhodium foils were used to assemble the stack.
The first set consisted of \mbox{25 \textmu m} thick foils manufactured by \cite{website_GoodFellow}.
The second set consisted of \mbox{18 \textmu m} thick foils taken from existing laboratory stock originally provided by the Department of Medical Physics at the University of Wisconsin.
These foils had already been used in an irradiation process over a year prior to the planned one.
Measurements were taken to ensure that there was no residual activity.
Molybdenum foils \mbox{(25 \textmu m)}, also supplied by GoodFellow, were used to simultaneously degrade the beam energy and verify the integrated beam current. 
In addition, \mbox{125 \textmu m} niobium foils were employed for beam energy degradation.
Finally, a \mbox{13 \textmu m} aluminium foil was used to hold the entire stack in place.
Rhodium foils contained \nuc{103}{Rh} with purities of 99.9\,\% and 99.47\,\%, respectively, for the GoodFellow foils and for the foils provided by the University of Wisconsin.
The molybdenum foils contained natural molybdenum with a purity of 99.9\%.
All foils were laser-cut into circles with a diameter of \mbox{6 mm}.
The weight of each foil was determined using an analytical scale (Shimadzu AUW120D), and the uncertainty was obtained by calculating the standard deviation from repeated scale measurements.
The arrangement of the foil stack was based on the predicted shape of the excitation function from the TALYS-based Evaluated Nuclear Data Library (TENDL), as shown in \fig{\ref{fig:plot_cross-section_foils}}.
Due to the steeper slope of the excitation function and the increase in stopping power at lower energies, the thinner rhodium foils were placed in the low energy regime.
The thicker rhodium foils were placed in the higher energy regime, except for one at the end where the proton beam stops.
The beam energy and its associated uncertainty for each foil were calculated using the LISE\texttt{++} software~(\cite{website_Lise++, paper_Lise++_Hubert}).
The uncertainty in the energy was computed using the propagation of uncertainty in the foil thickness and the standard deviation of proton straggling.
The initial beam energy of the BMC was \mbox{$18.12(7)$ MeV}~(\cite{paper_BeamEnergy}).
The first molybdenum foil at \mbox{$\sim18$ MeV} was used to verify the integrated beam current via the well-known monitor reaction \pirMo~(\cite{monitor-reactions_new}).

\subsection{Procedure for Cross-Section Measurements}
\label{subsec:procedure-cross-section-measurements}
The target station was assembled using an \mbox{8-mm} diameter circular collimator.
This collimator ensured that the \mbox{6-mm} diameter foils were completely irradiated.
Since the branching ratio of the peak of interest from \nuc{103m}{Rh} to \nuc{103}{Rh} is only 0.0684(35)\%~(\cite{NuclearDataSheet_A103}), a large amount of integrated beam current had to be delivered to minimise statistical uncertainty.
Based on preliminary measurements and literature data, it was estimated that a minimum integrated beam current of \mbox{2.25 mC} was required to ensure a sufficient signal-to-noise ratio at the peak of interest in the low-energy region.
As the target station is not cooled, a `Pt100' temperature sensor was mounted on the back of the target holder to monitor the temperature during irradiation.
The resistance was read out using a multimeter (HP 34401A).
Thermal paste was used to improve the conductivity between the holder and the sensor.
A temperature limit of \mbox{130 °C} was set with a safety margin to prevent components of the target station from melting.
To achieve the required integrated beam current and remain below the temperature limit, several short irradiations (\mbox{$\sim$15 min}) were performed over a span of eight days.
Therefore, a beam correction factor had to be applied to accurately account for non-negligible decay during the 8-day irradiation period.
Two different beam correction factors were required: one for a single decay, which was used to calculate the integrated beam current through the molybdenum foil; and another for a sequential decay chain, used to calculate the cross section of the \pirRh\, reaction.
The general decay notation is given as
\begin{equation}
    \mathrm{^{A}_{Z}X}\, \xrightarrow{\lambda_1}\, \mathrm{^{A'}_{Z'}X'}\, \xrightarrow{\lambda_2}\, \mathrm{^{A''}_{Z''}X''}\ ,
\end{equation}
whereas for single decay, only the first two nuclides are considered, while all three are included for a second-order decay.
The decay constants are denoted by $\lambda_1$ and $\lambda_2$, respectively.
The general beam correction factor for single decay at the time of End of Bombardment (EoB) is given as
\begin{equation}
    f_\mathrm{C,1}(\lambda_1) = \frac{N_0(t_\mathrm{EoB})}{N_1(t_\mathrm{EoB},\lambda_1)}\ ,
    \label{eq:correction-factor_single}
\end{equation}
where $N_0(t_\mathrm{EoB})$ is the total number of nuclei \textit{produced} of \mbox{$\mathrm{^{A}_{Z}X}$} at time $t_\mathrm{EoB}$ and $N_1(t_\mathrm{EoB})$ is the number of nuclei \textit{existing} of \mbox{$\mathrm{^{A}_{Z}X}$} at time $t_\mathrm{EoB}$ (with its decay constant, $\lambda_1$).
These are derived by solving the two differential equations
\begin{equation}
    \frac{\mathrm{d}N_{0}}{\mathrm{d}t} = P(t)\ ,\quad\frac{\mathrm{d}N_1}{\mathrm{d}t} = P(t) - \lambda_1\,N_1(t)\ ,
    \label{eq:correction-factor_diff-eq_single}
\end{equation}
where $P(t)$ is the production rate.
Since the production rate is proportional to the beam current, the relation
\begin{equation}
    P(t) = \alpha\,I(t)
\end{equation}
is used, where $\alpha$ is an unknown constant and $I(t)$ is the beam current at time $t$.
The solution of the two differential equations can be written as
\begin{subequations}
\begin{align}
    N_0(t) &= \alpha\int_{t_\mathrm{BoB}}^{t}I(t')\ \mathrm{d}t'\ ,\\
    \begin{split}
    N_1(t,\lambda_1) &= \alpha\,\exp\big(-\lambda_1\,(t-t_\mathrm{BoB})\big)\\
    &\qquad\qquad\int_{t_\mathrm{BoB}}^{t}I(t')\,\exp(\lambda_1\,t')\ \mathrm{d}t'\ ,
    \end{split}
\end{align}
\end{subequations}
where $t_\mathrm{BoB}$ is the time at the Beginning of Bombardment~(BoB).
The unknown constant $\alpha$ cancels out in the equation for the general beam correction factor (\equ{\ref{eq:correction-factor_single}}).
The beam correction factor for a multiple decay of second-order requires the additional differential equation
\begin{equation}
    \frac{\mathrm{d}N_2}{\mathrm{d}t} = \lambda_1\,N_1(t)-\lambda_2\,N_2(t)\ ,
\end{equation}
where $N_2(t)$ is the number of nuclei \textit{existing} of \mbox{$\mathrm{^{A'}_{Z'}X'}$} at time~$t$ with its decay constant~$\lambda_2$.
The solution of this differential equation is
\begin{equation}
\begin{split}
    N_2(t,\lambda_1,\lambda_2) &= \lambda_1\,\exp\big(-\lambda_2\,(t-t_\mathrm{BoB})\big)\\
    &\qquad\qquad\int_{t_\mathrm{BoB}}^{t}N_1(t')\,\exp(\lambda_2\,t')\ \mathrm{d}t'\ .
\end{split}
\end{equation}
This allows the general beam correction factor for a multiple decay of second-order at the EoB to be calculated as
\begin{equation}
     f_\mathrm{C,2}(\lambda_1,\lambda_2) = \frac{N_0(t_\mathrm{EoB})}{N_1(t_\mathrm{EoB},\lambda_1)+N_2(t_\mathrm{EoB},\lambda_1,\lambda_2)}\ ,
    \label{eq:correction-factor_multiple}
\end{equation}
where the constant $\alpha$ is cancelled out once again.\\
The integrated beam current, $I_\mathrm{C}$, was measured using the first molybdenum foil through the well-known monitor reaction \pirMo.
It can be calculated as
\begin{equation}
    I_\mathrm{C} = \frac{A_\mathrm{^{95m}Tc}(t_\mathrm{EoB})}{\lambda_\mathrm{^{95m}Tc}}\frac{q}{\sigma_\mathrm{fit}}\frac{A_\mathrm{T}}{m_\mathrm{T}}\frac{M}{N_\mathrm{A}}\frac{1}{\beta\,\gamma}\,f_\mathrm{C,1}(\lambda_\mathrm{^{95m}Tc})\ ,
    \label{eq:integrated-current}
\end{equation}
where $A_\mathrm{^{95m}Tc}(t_\mathrm{EoB})$ is the activity of \nuc{95m}{Tc} at the EoB with its decay constant $\lambda_\mathrm{^{95m}Tc}$, $q$ is the elementary charge, $\sigma_\mathrm{fit}$ is the fitted cross section from the available experimental data from other authors of the monitor reaction \pirMo, $A_\mathrm{T}$ is the surface area of the \mbox{6-mm} diameter foil hit by the proton beam, $m_\mathrm{T}$ is the mass of the foil, $M$ is the molar mass of the target material, $N_\mathrm{A}$ is Avogadro's constant, $\beta$ is the isotopic ratio of the target nucleus in the target material and $\gamma$ is its stoichiometric number.\\
Since the measured decay radiation does not originate from the \nuc{103}{Pd} produced, but from its decay product \nuc{103m}{Rh}, another factor must be calculated and included in the cross-section calculation.
This factor is essential because it connects the measured activity of \nuc{103m}{Rh} with the activity of \nuc{103}{Pd}.
Since \nuc{103m}{Rh} has a much shorter half-life than \nuc{103}{Pd}, equilibrium is quickly reached and this factor can be simplified as
\begin{equation}
    \frac{A_\mathrm{^{103}Pd}(t_\mathrm{EoB})}{A_\mathrm{^{103m}Rh}(t_\mathrm{EoB})} = 1 - \frac{\lambda_\mathrm{^{103}Pd}}{\lambda_\mathrm{^{103m}Rh}}\ .
\end{equation}
The cross section can now be calculated as
\begin{equation}
\begin{split}
    \sigma_\mathrm{0} &= \left[\frac{A_\mathrm{^{103m}Rh}(t_\mathrm{EoB})}{\lambda_\mathrm{^{103}Pd}}\right]\left[\frac{A_\mathrm{^{103}Pd}(t_\mathrm{EoB})}{A_\mathrm{^{103m}Rh}(t_\mathrm{EoB})}\right]\\
    &\qquad\qquad\left[\frac{q}{I_\mathrm{C}}\frac{A_\mathrm{T}}{m_\mathrm{T}}\frac{M}{N_\mathrm{A}}\frac{1}{\beta\,\gamma}\,f_\mathrm{C,2}(\lambda_\mathrm{^{103}Pd},\lambda_\mathrm{^{103m}Rh})\right]\ ,
\end{split}
\label{eq:cross-section_general}
\end{equation}
where $A_\mathrm{^{103m}Rh}(t_\mathrm{EoB})$ is the activity of \nuc{103m}{Rh} at the EoB.\\
Each rhodium foil was measured from both sides using the SDD due to the significant self-attenuation at a photon energy of \mbox{40 keV}.
Therefore, the cross section was calculated independently for each side (\equ{\ref{eq:cross-section_general}}) and then combined to give the final cross section for each foil using the equation
\begin{equation}
    \sigma = \frac{\sigma_\mathrm{0,front} + \sigma_\mathrm{0,back}}{2}\frac{1}{f_\mathrm{SA}}\ ,
    \label{eq:cross-section_final}
\end{equation}
where $f_\mathrm{SA}$ accounts for self-attenuation and is given by
\begin{equation}
    f_\mathrm{SA} = \frac{1}{(\mu/\rho)\,d}\Big[1 - \exp\big(-(\mu/\rho)\,d\big)\Big]\ ,
\end{equation}
where $(\mu/\rho)$ is the mass attenuation coefficient of \nuc{103}{Rh} and $d$ is the thickness of the measured rhodium foil.

\section{Results and Discussion}
\label{sec:results}
\subsection{Irradiation}
\label{subsec:irradiation}
\begin{figure}[pos=h]
    \centering
    \includegraphics[width=\linewidth]{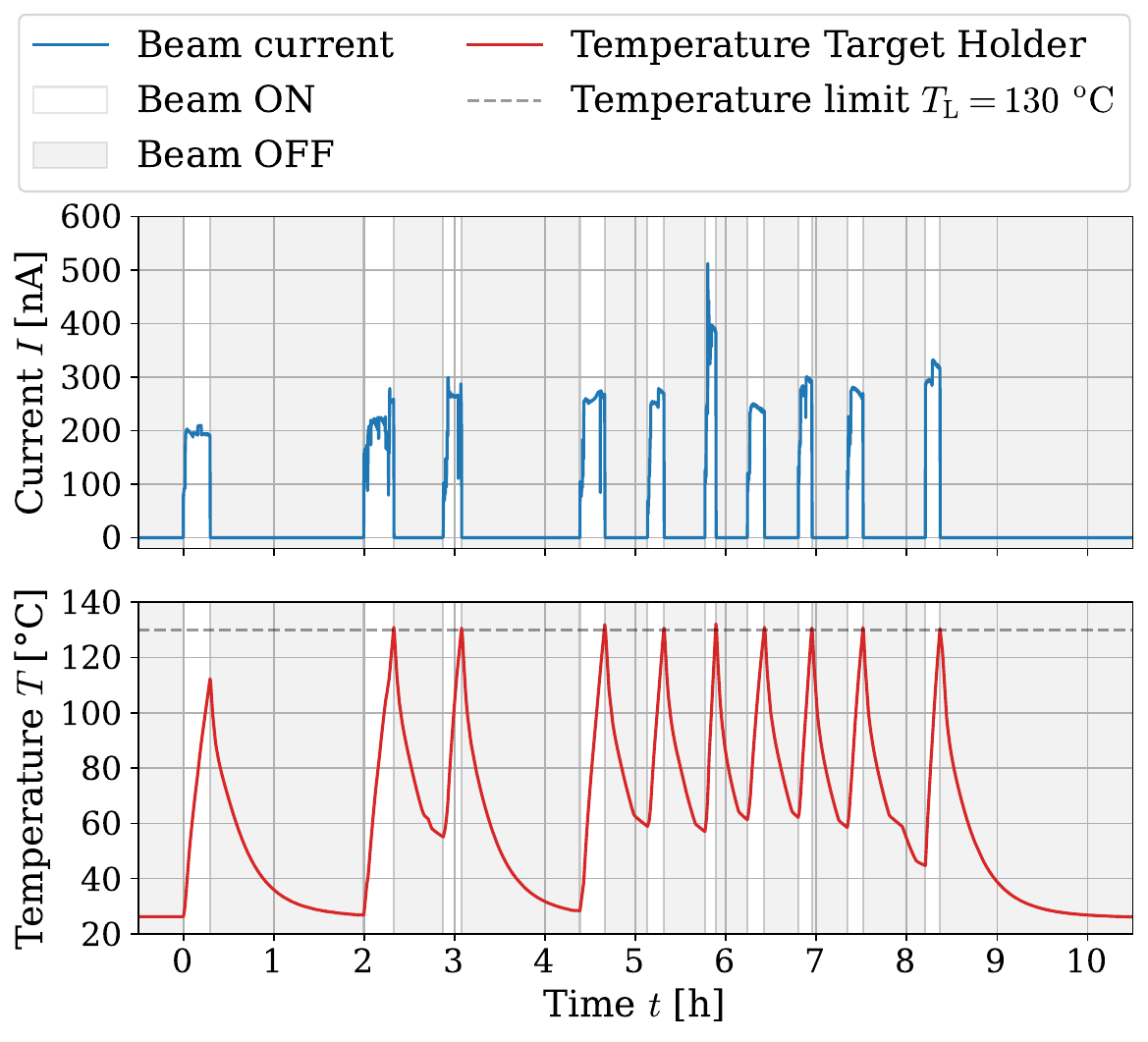}
    \caption{Proton beam current of the BMC onto the coin (top) and the simultaneous temperature of the target holder~(bottom) of a representative irradiation day.}
    \label{fig:plot_beam-temperature}
\end{figure}

The irradiations were conducted over a period of eight days, with the beam being delivered to the target on five of those days.
Several short irradiations were performed in order to stay below the chosen temperature limit, each with an integrated beam current of \mbox{$\sim$180 \textmu C}.
\fig{\ref{fig:plot_beam-temperature}} shows a representative irradiation day.
The upper plot shows the collimated current that hit the coin measured by the electrometer.
The lower plot shows the temperature of the target holder, measured by the `Pt100' temperature sensor.
For clarity, periods of beam-on and beam-off operation at the BMC are highlighted.
After each irradiation, the target holder was vented to atmospheric pressure and allowed to cool to around \mbox{60 °C} before the next run started.
This temperature was chosen because the cooling rate is almost linear between \mbox{130 °C} and \mbox{60 °C}.
This was done to increase the total integrated beam current over the course of a day.
Cooling generally follows an exponential curve, as can be seen clearly after the last
run of the day.
On closer inspection, it can be seen that the temperature limit is reached more quickly for higher currents than for lower ones, as expected.
The temperature increase is almost linear for all runs and the curves only flatten slightly.
This suggests that the temperature would rise to several hundred or even thousands of degrees Celsius before equilibrium is reached.
Before starting a new run, an additional small detail becomes visible when the target holder temperature is around \mbox{60 °C}.
Here, there is a bend in the temperature curve where the cooling slows down.
This refers to the brief period before the next irradiation begins, during which the target station is already in a vacuum.\\
Another important detail that can be seen are the individual beams of this day of irradiation.
Even these small beams display variability in the intensity of the delivered beam.
Some of them vary considerably.
This supports the introduction of the beam correction factor for irradiation (\equ{\ref{eq:correction-factor_single}} \& \equ{\ref{eq:correction-factor_multiple}}).
Significant fluctuations in the beam current over a period of time on the order of the decay half-life mean that the constant production rate assumption is invalid in this case.
The beam correction factor accounts for decay between irradiations and enables the effective integrated current at EoB to be accurately calculated for any generalised irradiation sequence, given the half-life of the decay of interest.
Therefore, this beam correction factor is essential for the irradiation process, which takes place over several days.\\

\subsection{Current Verification}
\label{subsec:current-verification}
\begin{figure}[pos=h]
    \centering
    \includegraphics[width=1\linewidth]{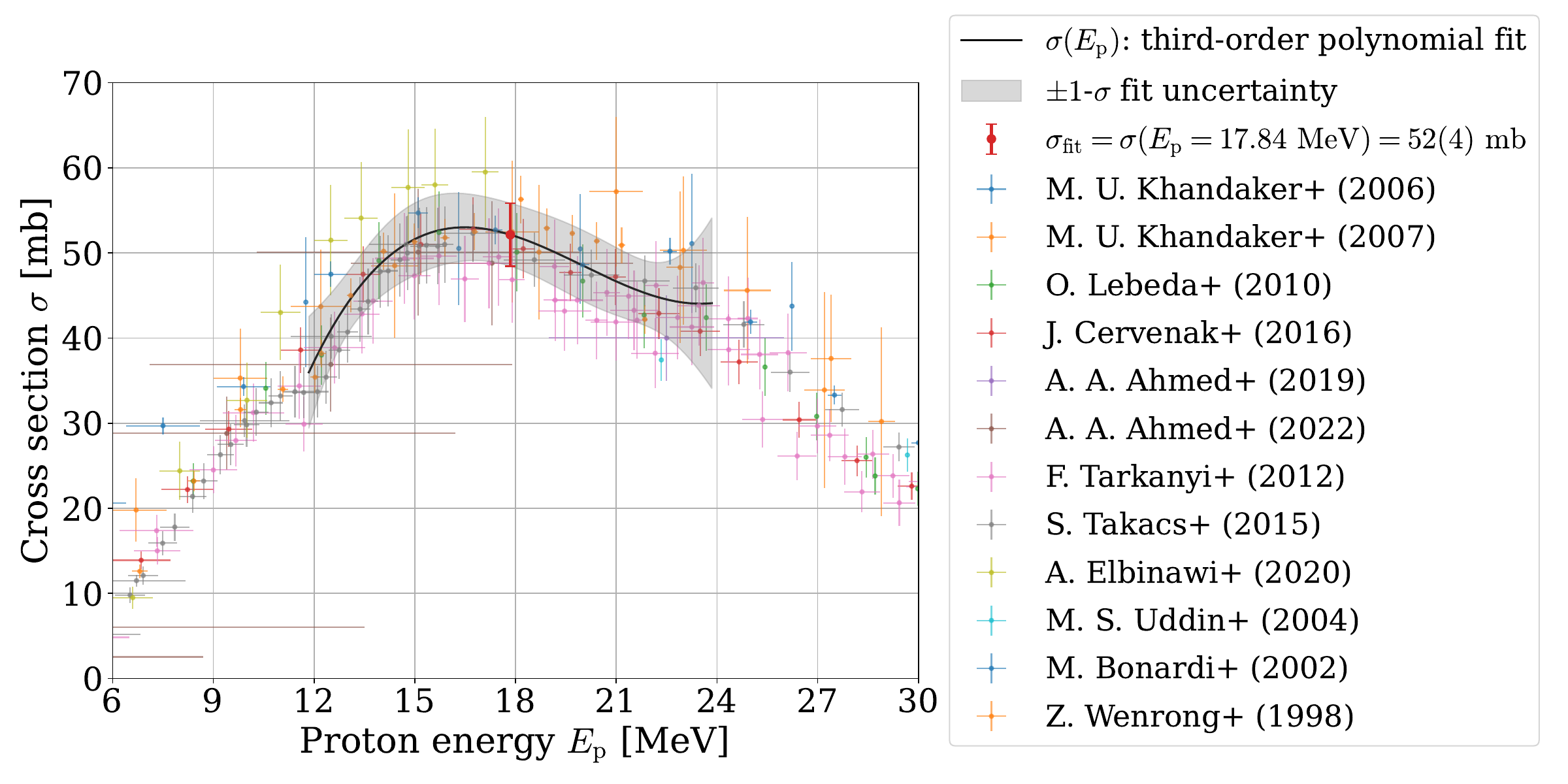}
    \caption{Available experimental cross-section data of the proton-induced reaction \pirMo, fitted by a third order polynomial centered around the proton energy of the first molybdenum foil~(\cite{paper_CS_Khandaker, paper_CS_Khandaker_1,paper_CS_Lebeda,paper_CS_Cervenak,paper_CS_Ahmed,paper_CS_Ahmed_0,paper_CS_Tarkanyi,paper_CS_Takacs_0,paper_CS_Elbinawi_0,paper_CS_Uddin,paper_CS_Bonardi,paper_CS_Wenrong}).}
    \label{fig:plot_cross-section_natMo}
\end{figure}

As the total irradiation took place over the course of eight days, the half-life of the produced nuclide had to be longer than a week to enable precise current verification. 
Nuclides with a half-life of less than a week were not suitable for this purpose, as by the end of the irradiation, a significant proportion of the initial produced nuclides would have decayed, leading to increased uncertainty in the current verification.
Therefore, the monitor reaction \pirMo\ was used, with \nuc{95m}{Tc} having a half-life of \mbox{61(2) days}~(\cite{NuclearDataSheet_A95}).
To calculate the integrated beam current for all irradiations, the cross section of the first molybdenum foil for this monitor reaction is required.
To achieve this, a third-order polynomial is fitted to the available experimental data (see \fig{\ref{fig:plot_cross-section_natMo}}).
A window size of \mbox{12 MeV} was used, centering on the proton energy of the molybdenum foil in question.
One advantage of this reaction is that the excitation function remains nearly constant around \mbox{18 MeV}.
This means that small deviations in beam energy have an insignificant impact on the calculated integrated beam current.
The integrated beam current was then calculated using \equ{\ref{eq:integrated-current}}, resulting in
\begin{equation*}
    I_\mathrm{C} = 2\stick640(220)\ \text{\textmu C}\ ,
\end{equation*}
where the largest sources of uncertainty are in the fitted cross section (\mbox{$\pm\ 8\, \%$}) and the half-life of \nuc{95m}{Tc} (\mbox{$\pm\ 3.3\, \%$}).
To eliminate the largest source of uncertainty in future measurements, a single molybdenum foil should be irradiated, and the beam current should be measured using a Faraday cup.
The calculated cross section for this reaction could then be used as a reference, resulting in independence from the available experimental data for the \pirMo\,reaction. \\
The current of all irradiations was also measured using an electrometer.
This resulted in an integrated beam current of
\begin{equation*}
    I_\mathrm{C,R} = 2\stick659(8)\ \text{\textmu C}\ ,
\end{equation*}
where the uncertainty only represents the overall accuracy of the electrometer.
This integrated beam current was scaled down from the \mbox{8-mm} collimator to the area of the \mbox{6-mm} foils.
This can only be done if the beam is homogeneous across the entire collimated area.
If the beam were Gaussian and focused on the centre of the foils, then much more charge would be delivered to the centre than to the edges.
This would result in a higher integrated beam current on the foils than that stated by the irradiation readout, which assumes a homogeneous beam over the entire collimated area. 
Another factor that would increase the readout current is the escape of secondary electrons.
Protons deposit a positive charge on the target, so if some electrons escape, the measured charge on the target increases.
To avoid this, a bias ring with a negative voltage is normally used.
However, as the target heats up during irradiation, the insulators start to leak current. 
This leads to a decrease in the current measured on the target. Due to this temperature issue, the bias voltage was not applied.
Previous tests have shown that the effect of escaping electrons is negligible in this setup.\\
Nevertheless, to account for a non-uniform beam and other inaccuracies, the integrated beam current~$I_\mathrm{C}$ out of the calculation over the molybdenum foil was used for subsequent calculations.

\subsection{Activity Measurement}
\label{subsec:activity-measurement}
\begin{figure}[pos=h]
    \centering
    \includegraphics[width=1\linewidth]{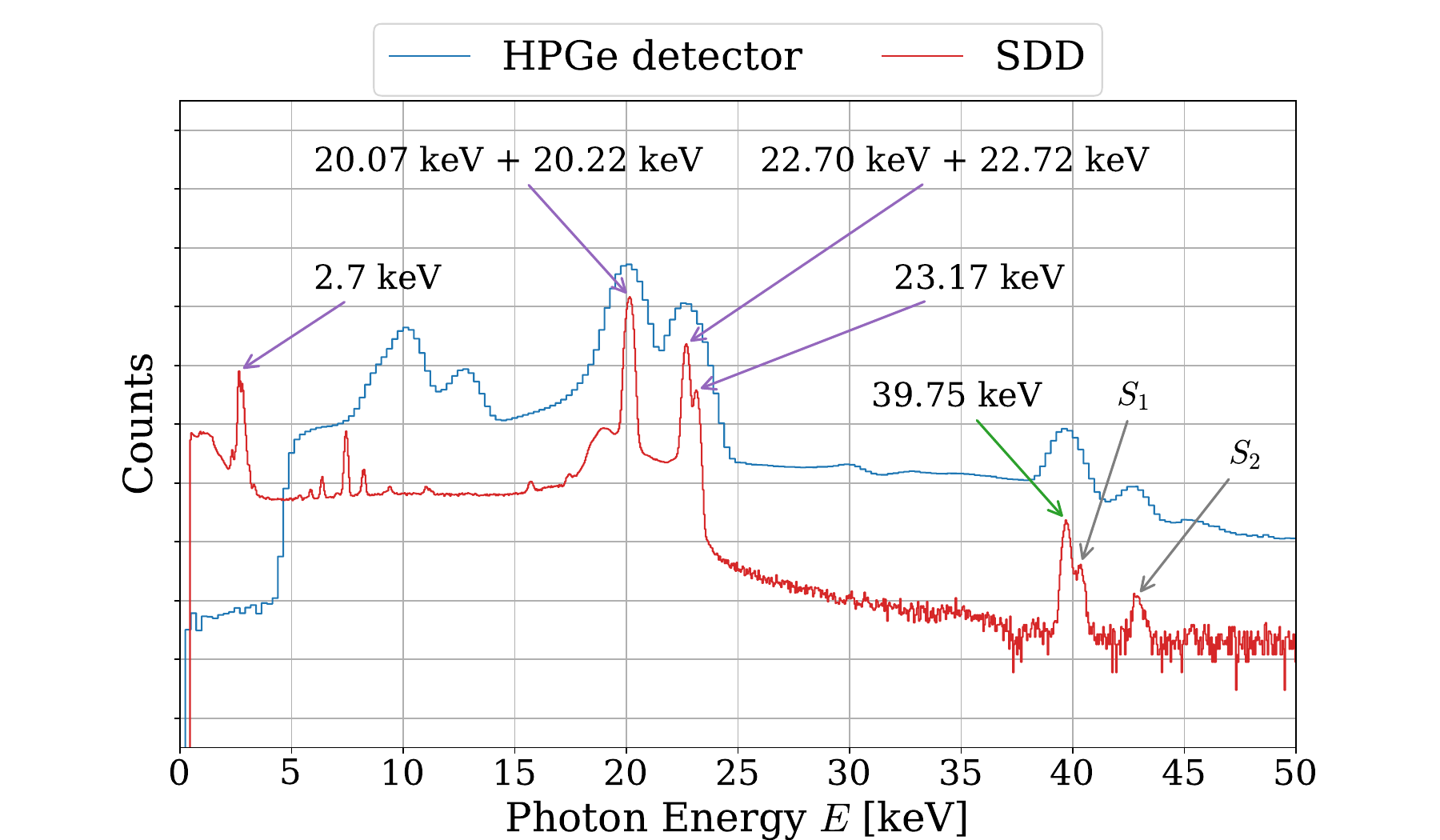}
    \caption{Spectra of a rhodium foil, as measured by an HPGe detector after an earlier irradiation before this study, and as measured by an SDD after irradiation in this study. The violet arrows indicate the X-rays from the decay of \nuc{103}{Pd}, while the green arrow indicates the \mbox{$\gamma$-ray}. The grey arrows indicate the summation peaks ($S_1$ \& $S_2$) of the strong X-rays. The counts are plotted on a logarithmic scale~(\cite{NuclearDataSheet_A103}).}
    \label{fig:plot_spectra}
\end{figure}

The SDD was used to measure all rhodium foils from both sides to precisely account for self-attenuation.
An example of such a spectrum can be seen in \fig{\ref{fig:plot_spectra}}.
The branching ratio of all X-rays is high compared to the $\gamma$-ray at \mbox{39.75 keV}.
As a result, summation peaks appear around \mbox{40 keV}, \mbox{43 keV} and even \mbox{46 keV} when the rhodium foil is too active or the detector-to-sample distance is too short.
Therefore, the distance between the foil and the detector was adjusted to minimise summation effects.
Consequently, the SDD spectrum shown was not used for the cross-section calculation.
For comparison, the spectrum acquired using an HPGe detector on the same foil irradiated in an earlier irradiation is also plotted.
The increased resolution of the SDD compared to the HPGe detector is immediately apparent.
The full width at half maximum of all peaks is lower, meaning that closer peaks can be distinguished.
An example of this is the $\gamma$-ray peak at \mbox{39.75 keV} and the nearby summed peak (pile-up) of two X-rays at \mbox{20 keV}.
These two peaks cannot be distinguished using the HPGe detector, but can be distinguished using the SDD.
Therefore, if the data had been obtained with the HPGe detector, it would not have been possible to identify the additional interfering peak, which would lead to increased peak activity and, consequently, to an incorrect cross-section result.
This perfectly illustrates why the SDD is necessary for obtaining valuable data.
These summed peaks result from two X-rays entering the detector almost simultaneously.
The SDD can detect and exclude pile-ups, but only up to a certain count rate.
As the count rate increases, the probability that two photons will be detected within the SDD's peaking time also increases.
However, if two incident photons are too close together in time, they cannot be detected as a pile-up, creating a summation peak.

\subsection{Cross-section Measurement}
\label{subsec:cross-section}
\begin{figure*}[pos=h]
    \centering
    \includegraphics[width=1\linewidth]{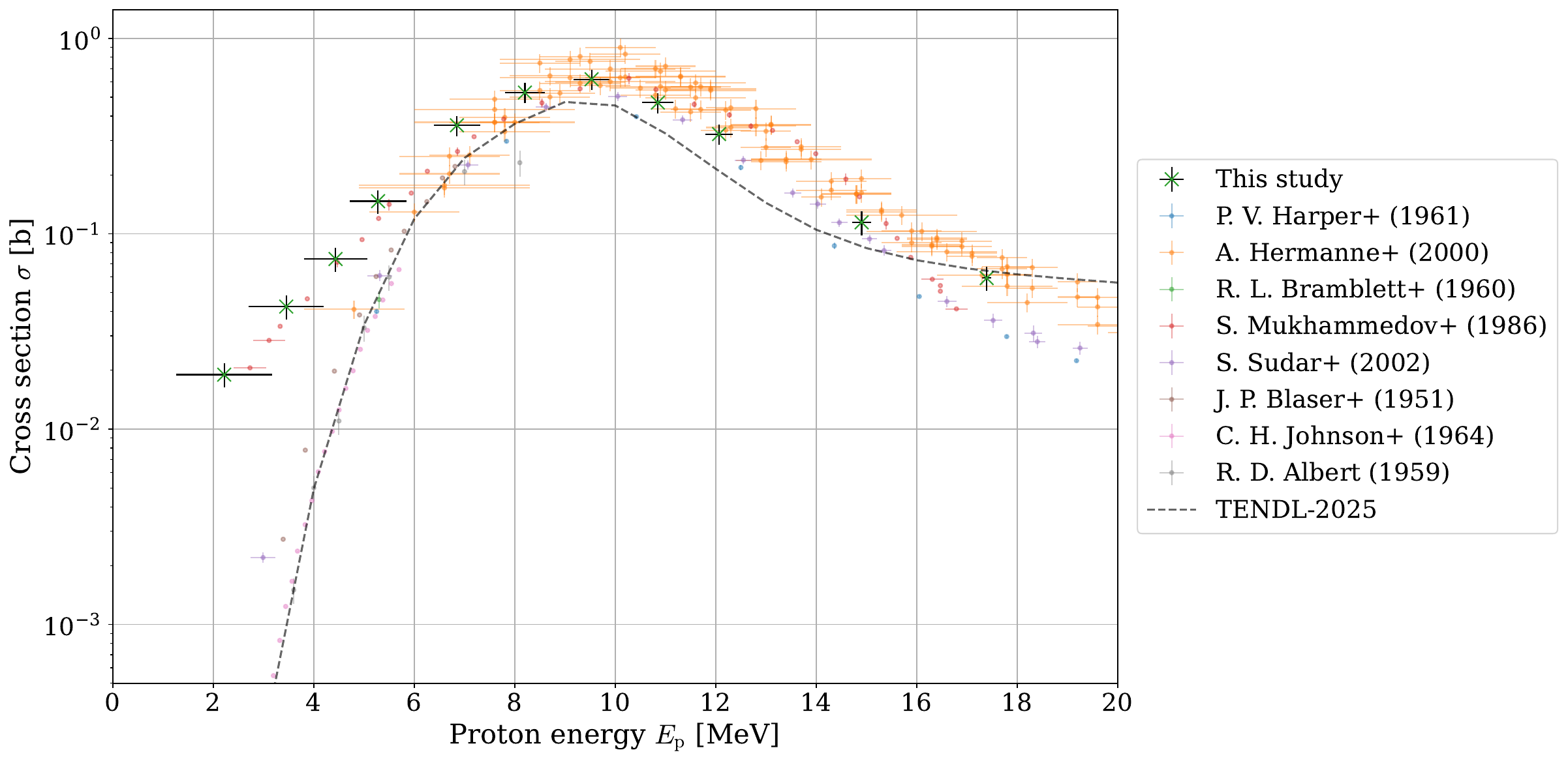}
    \caption{Calculated cross sections of the proton-induced reaction \pirRh\, alongside with experimental data from other authors and the theoretical model of TENDL~(\cite{paper_CS_Harper, paper_CS_Hermanne,paper_CS_Bramblett,paper_CS_Mukhammedov,paper_sudar-measurements-2002, paper_CS_blaser,paper_CS_Johnson,paper_CS_Albert,journal_TENDL}).}
    \label{fig:plot_cross-section}
\end{figure*}

The cross sections of each side of the foil were calculated with \equ{\ref{eq:cross-section_general}} using the peak areas of the $\gamma$-ray at \mbox{39.75 keV}.
The last rhodium foil was excluded from the cross-section calculation because the proton beam ended within this foil, as determined by the energy calculation.
The resulting cross-section values are shown in \fig{\ref{fig:plot_cross-section}} and listed in \tab{\ref{tab:cross-section}}.
\begin{table}[pos=h]
    \centering
    \begin{tabular}{c c}
        \toprule
        Proton Energy $E_\mathrm{p}$ [MeV] & Cross Section $\sigma$ [mb]\\
        \midrule
        $2.2(10)$ & $19.0(27)$\\
        $3.5(8)$ & $42(6)$\\
        $4.4(6)$ & $74(10)$\\
        $5.3(6)$ & $146(20)$\\
        $6.8(5)$ & $360(40)$\\
        $8.2(4)$ & $530(60)$\\
        $9.53(35)$ & $620(70)$\\
        $10.85(31)$ & $470(60)$\\
        $12.07(27)$ & $320(40)$\\
        $14.90(19)$ & $114(16)$\\
        $17.39(9)$ & $59(8)$\\
        \bottomrule
    \end{tabular}
    \caption{Calculated cross sections for the proton-induced reaction \pirRh.}
    \label{tab:cross-section}
\end{table}
As can be seen, the TENDL theoretical model mostly predicts lower cross sections than those reported in this work.
This difference increases in the low-energy regime.
The measured cross section at \mbox{$17.39(9)$ MeV} is the only one that overlaps with TENDL within its error.
Below \mbox{8 MeV}, two different data trends can be seen.
One of these is reproduced by TENDL, while the other is consistent with the present results and aligns with the data reported by \cite{paper_CS_Mukhammedov}.
However, it is notable that the calculated cross section in this study aligns with various experimental data from other authors.
It can also be seen that the uncertainty in the proton energy of the calculated cross sections increases as the proton energy decreases.
This is because the distribution of proton energies becomes broader after each foil, a process known as ‘straggling’.
This increases uncertainty in the proton energy.
Another source of uncertainty is the thickness of each foil in the stack.
Consequently, the uncertainty in the proton energy at the end of the stack is naturally the greatest.
This is also evident in \tab{\ref{tab:cross-section}}.
One possible reason for the higher calculated cross sections below \mbox{8 MeV} is the proton straggling.
If the shape of the excitation function in the proton energy range within the foil and its surroundings is linear, the straggling effect averages to zero throughout the foil and can be neglected, provided the proton energy distribution is Gaussian.
However, if the shape of the excitation function within a single foil and its surroundings cannot be described by a linear trend, the proton straggling will not cancel out.
This leads to an increased or decreased calculated cross section, depending on the actual shape of the excitation function within and around each foil.
If the shape of the excitation function within a single foil is not linear, this will contribute to the self-attenuation model producing an incorrect output, as this model requires a linear excitation function within the foils.
To obtain more accurate results below \mbox{8 MeV}, thinner rhodium foils should be used. 
The shape of the excitation function is more likely to be linear within thinner foils because they cover a smaller energy range.
Rhodium foils measuring \mbox{12 \textmu m} or less would be suitable for this purpose.
It would be best to eliminate proton straggling, but this is difficult to achieve in practice.
Generating a beam of low-energy protons with a precise energy distribution goes beyond the capabilities of the BMC.
A more pristine energy profile would be possible with a different accelerator, such as a Tandem accelerator.
Using different materials in the foil stack to reduce the energy of the proton beam would only slightly reduce the straggling effect and would not eliminate it entirely.

\section{Conclusions and Outlook}
\label{sec:conclusion-outlook}
Due to its decay characteristics, \nuc{103}{Pd} is gaining attention as a potential radionuclide for theranostic applications in nuclear medicine.
However, its limited availability remains a major bottleneck.
Using medical cyclotrons for its production could be a viable solution, especially since many medical cyclotrons are located at hospitals.
However, several challenges would need to be addressed, including accurate knowledge of the production cross section.
This paper presents cross-section measurements of the proton-induced reaction \pirRh\, between \mbox{2 MeV} and \mbox{18 MeV}, performed using the BMC.
The most suitable observable for determining this cross section is the $\gamma$-emission from the metastable decay product \nuc{103m}{Rh}.
Due to the short half-life of \nuc{103m}{Rh} compared to \nuc{103}{Pd}, transient equilibrium is rapidly reached, simplifying the calculation.
A stack of 21 foils, including a total of 12 rhodium foils, was irradiated and subsequently analysed using an SDD.
One molybdenum foil in the stack was used to verify the integrated beam current. 
The self-attenuation of the rhodium foils is taken into account in the cross-section calculation.
The calculated cross sections are consistent with previous measurements available in literature.
Deviation from the theoretical model TENDL only becomes significant in the low-energy region below \mbox{6 MeV}.
This may be due to significant proton straggling in the foils at the end of the stack. 
More importantly, however, the present results are consistent with independent experimental data reported by other authors.
The cross sections in the low-energy regime are of particular interest and were assessed in greater detail.\\
Future work will focus on irradiations using \mbox{12 \textmu m} rhodium foils in the low-energy regime. The aim is to obtain more accurate cross-section data around the threshold, which is important for the future production of \nuc{103}{Pd}.
Thinner foils will reduce the energy spread across each foil, improving the accuracy of the assigned proton energy.
For future irradiations, a water-cooled setup will be used, enabling much higher currents to be delivered and temperature issues to be resolved.
This would lead to shorter irradiation times, enabling the process to be completed within one day and increasing the overall irradiation efficiency.
Using thinner rhodium foils would require more charge to be delivered to obtain the same signal afterwards using the SDD, which would not be a problem with the water-cooled setup.
Finally, including a more detailed straggling effect in the cross-section calculation would improve the results further, since it is difficult to eliminate this effect in the low-energy regime using the BMC.
Ultimately, production methods will be developed and production tests will be conducted to verify the cross sections and demonstrate the feasibility of this method.\\
The experimental results reported in this paper will be crucial for achieving reliable production of \nuc{103}{Pd} in the context of pre-clinical and clinical studies on TRT involving CEs and AEs.

\printcredits

\section*{Declaration of Competing Interest}
The authors declare that they have no known competing financial
interests or personal relationships that could have appeared to influence
the work reported in this paper.

\section*{Acknowledgments}
We would like to acknowledge the contributions of the LHEP engineering and technical staff.
This research project was partially funded by the Swiss National Science Foundation (SNSF), Switzerland (grant: IZURZ2\_224901).

\section*{Data Availability}
Data will be made available on request.

\bibliographystyle{cas-model2-names}

\bibliography{references_final}



\end{document}